\documentclass[intlimits,twoside,a4paper]{article}
\usepackage[utf8]{inputenc}
\usepackage[normalem]{ulem}

\usepackage{graphics}

\usepackage[eqsecnum]{cmpj3}
\issue{2026}{29}{4}{43603}
\doinumber{10.5488/CMP.29.43603}

\title[Structural transmutations in LC colloids under an external electric field] 
{Structural transmutations in liquid-crystal colloids under an external electric field}

\author[A. Rebesh, B. Lev]{A. Rebesh\orcid{0000-0002-6784-1889}\thanks{Corresponding author: \email{nrebesh@gmail.com}.},
B. Lev\orcid{0000-0003-3905-2070}}
\address{
Bogolyubov Institute for Theoretical Physics of the
NAS of Ukraine, 14-b Metrolohichna Str., 03143 Kyiv, Ukraine
}


\date{Received 15 September 2026; revised 24 October 2026; accepted 29 October 2026; published 30 December 2026}

\begin{document}

\maketitle

\begin{abstract}
We theoretically investigate the peculiarities of the behavior of solid particles dispersed in a liquid crystal and the formation of new structures induced by an external electric field. Spherical colloidal particles
interact through the elastic deformation of the liquid-crystal director field, which can lead to nontrivial collective
behavior manifested by the formation of spatial structures. An external electric field induces a
dipole moment in each particle, and the resulting additional dipole--dipole interactions can lead to the
formation of a three-dimensional crystalline structure in the isotropic phase. In the nematic phase, both cellular
and chain-like structures can be observed. We propose a simple theoretical model to describe and explain
the nontrivial collective behavior of liquid-crystal colloids and structural transformations under a static external electric field.

\printkeywords

%\pacs 61.30.-v, 61.30.Gd, 61.30.Jf, 61.30.Dk, 82.70.Dd 

\end{abstract}

\section{Introduction}

Liquid-crystal colloids are composite systems in which dispersed particles interact with the surrounding liquid-crystal medium. These interactions, together with the orientational order of the liquid crystal, give rise to a variety of structural organizations and distinctive physical properties. Such systems have attracted considerable attention due to  their potential applications in biology, chemistry, medicine, and industry \cite{Lav,Lav2014,b1,b5}. The collective behavior of colloidal particles plays a key role in determining the mechanical and optical properties of these composite materials \cite{hu,b6,Stark_1999}.

A substantial body of research has addressed the interactions between colloidal particles in liquid crystals and the structures that emerge as a result. Depending on the particle size, surface anchoring conditions, and geometry of the system, particles can form straight chains \cite{Poulin_1998,Poulin_1997} and inclined chains~\cite{Smalyukh_2005,Kuzmin_2005,Kotar_2006}. Two-dimensional crystalline structures were observed at liquid-crystal–air interfaces and in quasi-two-dimensional colloidal systems confined in thin cells \cite{Nazarenko_2001,Smalyukh_2004,Musevic_2006}. Three-dimensional crystalline arrangements were also reported \cite{nych1}. These findings demonstrate that the structural organization of colloidal particles is strongly influenced by the effective interactions mediated by the surrounding liquid crystal.

One of the principal mechanisms underlying these interactions is the elastic deformation of the director field. The interaction energy associated with director distortions depends on the separation and physical characteristics of the particles, as well as on the anchoring conditions at their surfaces. Various theoretical approaches were developed to describe these effects \cite{lu,lev1,sil,te1,te2,st1,st2,Kim,Ch}. In particular, two approaches to describing the surface anchoring were considered. In the first, the director distribution at the surface of a given particle is  self-consistently determined by the influence of all the other particles in the system~\cite{lev1,lev2}. In the second, the director configuration near each particle is determined primarily by that particle, with the anchoring condition serving as a boundary condition for the director field. Under strong anchoring, the resulting director distortions may be accompanied by the formation of topological defects, which were investigated \cite{te2,st1,st2}.

The overlap of the distorted regions surrounding colloidal particles can give rise to effective interactions and influence their spatial organization \cite{st1,st2,lev2,Ogn,Gu,Lou}. The character of these interactions depends on the distance between particles and on the physical properties of the liquid-crystal medium. At short distances, interactions associated with variations in the scalar order parameter, which measures the degree of orientational ordering of the molecules, can be important, whereas at larger distances, elastic interactions mediated by distortions of the director field can dominate \cite{st1,st2,fg1,fg2}. In addition to these direct elastic mechanisms, colloidal particles interact indirectly through the solvent, namely through changes in its interfacial free energy. Surface anchoring induces around each particle a layer of modified orientational order; in the isotropic phase, this is a paranematic wetting layer, that is, a layer of weak orientational order induced by the surface in the otherwise isotropic liquid crystal, whose thickness is of the order of the nematic correlation length and grows on approaching the nematic--isotropic transition~\cite{st1,fg1}. When the wetting layers of neighbouring particles overlap, the volume of perturbed solvent and the area of the interfaces between ordered and disordered regions change, so that the free energy of the system depends on the particle positions. This gives rise to an effective attraction mediated by the solvent rather than by direct particle--particle forces \cite{st1,fg1,fg2}. Close to the transition, the overlapping layers can condense into a nematic bridge between the particles; such capillary condensation was observed by force spectroscopy \cite{Kocevar2001} and was described theoretically \cite{Stark2004}. Since the shape and volume of the wetting region are determined by the arrangement of all neighbouring particles, this contribution is of a many-particle nature and cannot be reduced to a sum of independent pairwise interactions.

External electric fields provide another means of influencing the motion and structural organization of colloidal particles in liquid crystals. Experiments demonstrated bidirectional motion of colloidal particles in a nematic cell under an alternating electric field~\cite{Pish}, as well as electrically induced multiaxial rotations~\cite{Lap}. Nonlinear electrophoresis of dielectric and metallic spheres in a nematic liquid crystal was also  reported \cite{Lav}. These experimental observations were investigated theoretically using approaches that account for the coupling between colloidal particles and the liquid-crystal order, including numerical minimization of the Landau–de Gennes free energy.

Theoretical studies were also examined colloidal particles in confined nematic liquid crystals subjected to external electric or magnetic fields \cite{ChW,Ch2C,ChE}. Extending the  approaches developed for the bulk liquid crystals, these studies  described the  elastic interactions between particles in nematic cells and near the walls with planar or homeotropic boundary conditions. The predicted screening of elastic interactions was  compared with experimental results for homeotropic cells over a range of particle separations and for planar cells with different thicknesses \cite{Tovkach2022}. Together, these studies provide an important basis for understanding how confinement, director distortions, and external fields influence colloidal interactions.

Despite this progress, most theoretical studies address the interaction between individual particles or small groups of particles, either without an external field or with the field acting on the director around a single particle \cite{ChW,Ch2C,ChE}. Field-induced ordering of dielectric particles, on the other hand, was described for electrorheological suspensions in isotropic solvents \cite{tao,tao1,kli,kli1,tho,cle}, where the elastic and wetting effects of a liquid-crystalline medium are absent. A unified description of how a static electric field changes the collective, many-particle organization of colloidal particles in a liquid crystal is therefore still lacking. In particular, it remains unclear how the field-induced dipole--dipole interaction, the elastic interaction mediated by the director field and the solvent-mediated wetting contribution together determine the transitions between homogeneous, ordered, cellular and chain-like states, and what role is played by the particle-depleted regions, whose boundaries induce director distortions and defects. Addressing this question requires the energetic consequences of the spatially nonuniform particle distribution to be included in the free-energy balance of the system.

To address this problem, in the present work we investigate the structural organization of colloidal particles in a liquid crystal under a static external electric field, taking into account electrostatic dipole–dipole interactions and elastic interactions mediated by deformations of the director field. In the isotropic phase, we consider field-induced dipole–dipole interactions and use established results for three-dimensional crystalline ordering in electrorheological suspensions \cite{tao,tao1} to describe the corresponding ordering of colloidal particles. We then examine the formation of cellular structures in the absence of an applied field and analyze how these structures are modified when the field is applied. Finally, we consider the emergence of chain-like structures in the nematic phase and discuss the role of director distortions and defects in the free-energy balance of the system.

\section{Field-induced solidification of colloids in the isotropic phase of a liquid crystal}

We consider a system of colloidal particles in the isotropic phase of the liquid crystal. In this phase, the long-range orientational order is absent, and on length scales larger than the nematic correlation length the liquid crystal behaves as an ordinary isotropic liquid. In particular, there are no long-range interactions mediated by elastic deformations of the director field. The difference from an ordinary isotropic liquid is that the molecules remain anisotropic and the system is close to the transition to the ordered phase. As a result, the particle surfaces induce a local paranematic order, giving rise to a short-range attractive interaction associated with spatial variations in the scalar order parameter \cite{st1,fg1}.
When an external electric field is applied, the system becomes analogous to an electrorheological fluid, which has been well-studied \cite{kli,kli1,tho,cle}. Typical systems of this type are suspensions of fine dielectric particles, with sizes of the order of a few micrometers, dispersed in an electrically nonconducting medium. In the absence of an electric field, the system behaves as a Newtonian fluid, whereas the applied electric field induces electric dipole moments in the particles. For spherical dielectric particles of radius $R_0$ and dielectric constant $\varepsilon _{p}$ suspended in a fluid of dielectric constant $\varepsilon _{f}$, the magnitude of the induced dipole moment is given by  
\begin{equation}
p=4\piup \varepsilon
_{0}\varepsilon _{f}\frac{\varepsilon _{p}-\varepsilon
_{f}}{\varepsilon _{p}+2\varepsilon _{f}}R_{0}^{3}E.
\end{equation}
Here, $\varepsilon _{0}$ is the vacuum permittivity. For two identical induced dipoles separated by a distance $r$, the electrostatic
dipole--dipole interaction energy is
\begin{equation}
U_{dd}=\frac{p^{2}\left(1-3\cos^{2}\theta\right)}{4\piup\varepsilon_{0}\varepsilon_{f}r^{3}},
\end{equation}
where $\theta$ is the angle between the applied field and the line connecting
the particles. The particles are treated as point dipoles, as in the
standard description of electrorheological suspensions \cite{tao,tao1}. 
Thus, the induced dipolar interaction is repulsive for particles separated
perpendicular to the field ($\theta=\piup/2$) and attractive, with twice the
magnitude, for particles aligned along the field ($\theta=0$). The latter case
is responsible for the field-induced chaining of the particles discussed below.
For the transverse configuration considered here at $\theta=\piup/2$, we have $U_{dd}=p^{2}/(4\piup\varepsilon_{0}\varepsilon_{f}r^{3})$. Substituting the expression for the magnitude of the induced dipole moment given above and simplifying, we obtain
\begin{equation}
U_{dd}=4\piup \varepsilon _{0}\varepsilon _{f}
\frac{(\varepsilon _{p}-\varepsilon _{f})^{2}}{(\varepsilon
_{p}+2\varepsilon _{f})^{2}}R_{0}^{3}E^{2}\left(\frac{R_{0}}{r}\right)^{3}.
\end{equation}
The field-induced dipole interaction can promote the formation of ordered structures in electrorheological suspensions. Depending on the field strength, the particles can first form chains oriented along the field direction and, at sufficiently high fields, develop a three-dimensional ordered structure \cite{kli,kli1,tho,cle,tao,tao1}. In particular, it was demonstrated that the high-field ordered state can be described by a body-centered tetragonal lattice \cite{tao1}. This behavior provides a useful reference case for the colloidal system considered here. When the electric field is applied within a certain range, a flow of colloidal particles with the formation of a dissipative structure can be observed. Upon reaching a critical field strength, an ordered structure with crystalline characteristics can develop. Thus, we shall pay particular attention to the fact that an external electric field can induce solidification of the medium.
In an isotropic liquid, field-induced organization is governed primarily by the electrostatic dipole--dipole interaction. In a nematic liquid crystal, however, this interaction is accompanied by elastic interactions associated with distortions of the orientational order \cite{Lav2014,Poulin_1997,Stark_1999}. 

Following the theoretical treatment of field-induced ordering in electrorheological suspensions \cite{tao,tao1}, we estimate the critical electric field for the formation of an ordered structure in an isotropic suspension as
\begin{equation}
E_{c}=\frac{(1-\nu )(\varepsilon _{p}+2\varepsilon _{f})}{|\varepsilon
_{p}-\varepsilon _{f}|}\sqrt{\frac{6kT}{\varepsilon _{0}\varepsilon
_{f}R_{0}^{3}\nu}},  \label{1}
\end{equation}
where $\nu$ is the volume fraction of the particles and $kT$ is the thermal energy. 

For a quantitative estimate, we use $\varepsilon_{p}=3.8$ for silica particles and
$\varepsilon_{f}\simeq11$, the dielectric constant of the isotropic phase of 5CB
just above the nematic--isotropic transition at $T_{NI}\simeq308$~K
\cite{Zavvou2023,Thoms2022}. We take $R_{0}=0.25$~\textmu{}m, within the size range of
the silica colloids dispersed in 5CB in \cite{Skarabot2010}, whose diameters run
from $125$~nm to $2.31$~\textmu{}m, together with $T=310$~K and a volume fraction
$\nu=0.35$ characteristic of dense colloidal suspensions. This gives the critical
value of the electric field $E_{c}\simeq0.5$~V/\textmu{}m, that is, about 25~V applied
across a cell of thickness $50$~\textmu{}m, which is experimentally accessible. Since
$E_{c}\propto R_{0}^{-3/2}$, the threshold rises steeply for smaller particles,
reaching several V/\textmu{}m at the lower end of this size range. Above the critical
value of the electric field, field-induced solidification of the colloidal
suspension is expected, leading to the formation of an ordered structure of
colloidal particles in the isotropic phase.

In the last, as a confirmation of this, one can use the fact of the movement of particles from the bottom surface when an electric field is applied. This distance from the surface can be calculated in a simple manner. The equilibrium distance from the surface is determined as the distance where the sum of the dipole--dipole repulsion between the particle and its image and the gravitational energy of the particle is minimal. Thus, the equilibrium condition is
\begin{equation}
\frac{\rm d}{{\rm d}h}\left[4\piup\varepsilon_{0}\varepsilon _{f}\frac{(\varepsilon _{p}-\varepsilon _{f})^{2}
}{(\varepsilon _{p}+2\varepsilon_{f})^{2}}R_{0}^{3}E^{2}\left(\frac{R_{0}}{2h} \right)^{3}+\delta \rho \frac{4\piup R_{0}^{3}}{3}gh\right]=0,
\end{equation}
where $\delta \rho =\rho _{p}-\rho_{lc}$ is the density difference between the colloidal particles and the liquid crystal, and $g$ is the gravitational acceleration. We can determine the equilibrium distance as 
\begin{equation}
h=R_{0}\left[\frac{9\varepsilon _{0}\varepsilon _{f}(\varepsilon_{p}-\varepsilon _{f})^{2}E^{2}}{8\delta \rho g R_{0}(\varepsilon _{p}+2\varepsilon _{f})^{2}}\right]^{1/4}.
\end{equation}
This expression holds provided the permittivity of the substrate is lower than that of the liquid crystal, so that the interaction with the image is repulsive. For silica particles with $R_{0}=0.25$~\textmu{}m, $\delta\rho\simeq10^{3}$~kg~m$^{-3}$ and $E=0.5$~V/\textmu{}m we obtain $h\simeq1.4$~\textmu{}m, which is well above the particle size and well below the cell thickness.

In this case, all particles are located at a certain distance from the surface and are primarily subject to the repulsive dipole--dipole interaction. In the nematic phase, however, no crystalline structure is expected. Instead, when an external electric field is applied, the elastic deformation of the liquid crystal gives rise to additional interactions between the colloidal particles, which can lead to the formation of other structures. These structural transformations can occur without changing other parameters, such as temperature or particle concentration. This raises the question of whether the structural transformations in the nematic phase can be explained by the elastic deformation of the liquid crystal induced by the presence of the external electric field.

\section{Cellular structure of colloidal particles in the nematic phase in the presence of an electric field}

To demonstrate the mechanism of the phase transition accompanied by the formation of an inhomogeneous particle distribution, we consider a system of spherical particles. The free energy of the system can be reduced to the well-known form describing a first-order phase transition with the formation of a new phase \cite{lev4,lang}. In this case, the free energy of the particle system in an ordinary colloidal suspension, within the self-consistent-field and many-particle approximations, can be written in the form
\begin{equation}
F=F_{p}+F_{s}+F_{n}, \label{FE}
\end{equation}
where
\begin{equation}
F_{p}=\int U(\textbf{r}-\textbf{r}^{\prime
})f(\textbf{r})f(\textbf{r}^{\prime })\,\rd\textbf{r} \rd\textbf{r}^{\prime }+...\label{FE1}
\end{equation}
is the free energy expressed in terms of the particle distribution function $f(\textbf{r})$ and $U(\textbf{r}-\textbf{r}^{\prime })$ represents the sum of all
interaction energies. The simplest form of the free energy includes only pairwise interactions. The entropy part of the free energy can be written in the standard form
\begin{equation}
F_{s}=kT \int \{f(\textbf{r})\ln f(\textbf{r})+[1-f(\textbf{r})]\ln [1-f(\textbf{r})]\}\rd\textbf{r}. \label{FE2}
\end{equation}
The entropy contribution to the free energy accounts for the restriction that two particles cannot occupy the same spatial position. The contribution to the free energy arising from the coupling between the particles and the surrounding medium can be modelled as
\begin{equation}
F_{n}=\int f(\textbf{r})\sum_{i}W(\textbf{r}_{i}-\textbf{r})\rd \textbf{r},
\end{equation}
where $W(\textbf{r})$ is a function describing the spatially localized surface anchoring interaction between the liquid crystal and the particle surface, evaluated at the $i$th particle with coordinate $\textbf{r}_i$. In liquid-crystal colloids, this contribution to the free energy is associated with the anchoring energy.

The minima of the free energy correspond to self-consistent-field solutions for $f(\mathbf r)$. Each thermodynamic state of the system corresponds to a solution $f(\mathbf r)$ describing a particular phase or spatial arrangement of the particles. For an inhomogeneous particle distribution, the corresponding solution determines a stable state of the system for the given interparticle interactions and temperature. For a homogeneous disordered distribution, the particle distribution function has the constant value $f(\mathbf r)=c$, where $c$ is the average relative the particle concentration. A spatially nonuniform distribution can then be represented as
$ f(\mathbf r)=c\pm\varphi(\mathbf r)$, 
where the upper sign corresponds to particle-rich regions and the lower sign to particle-depleted regions, and $\varphi(\mathbf r)$ describes the local deviation of the particle concentration from its average value. When the concentration inhomogeneities are smooth and their characteristic scale of changing deformation is much larger than the interparticle distance, 
$\varphi(\mathbf r)$ can be treated as a continuous local variation of the particle concentration.

Passing to a continuum description, we can express the free energy increment, associated with the inhomogeneous particle distribution as a power-series expansion using the long-wavelength extrapolation of the concentration, i.e., 
\begin{equation}
\varphi (\textbf{r}^{\prime }) =\varphi \left( \textbf{r}\right) +\rho_{i}\partial_{i}\varphi (\textbf{r})+\frac{1}{2}\rho_{i} \rho_{j}\partial _{j}\partial _{i}\varphi (\textbf{r}) + ... , 
\end{equation}
where $\rho=\textbf{r}^{\prime}-\textbf{r}$ is the distance between two particles. In the long-wavelength approximation, this part of the free energy can be written in the standard form:
\begin{equation}
\delta F\left( \varphi \right) =\int
\rd \textbf{r}\left[ \frac{1}{2 }l^{2}\left( \nabla \varphi
\right) ^{2}-\frac{1}{2}\mu ^{2}\varphi ^{2}+ \frac{1}{4}\lambda
\varphi ^{4}-\epsilon \varphi \right], \label{APFE}
\end{equation}
where $\mu ^{2}\equiv V-[{kT}/{c(1-c)}]$, $V=\int U( \rho)\rd \rho$ and $l^{2}=\int U(\rho)\rho^{2}\rd \rho$ (up to a numerical factor) is determined through the interaction energy.  
As an example, we can estimate $\lambda \approx \int \int U( \rho') U( \rho)\rd \rho \rd \rho'$ where $\rho $ and $\rho'$ denote the distance between pairs of different particles. A new coefficient $\epsilon =4\piup R_0^{2} W $ represents the contribution to the free energy associated with the wetting effect, where $R_0$ is the particle radius and $W$ is the anchoring energy density of the molecules of the surrounding medium at the particle surface. 

This is a well-known functional, which describes a first-order phase transition accompanied by cluster formation in a system of interacting particles \cite {lev4,lang,lin,lev3}. Thus, the system can be described in terms of the concentration, which serves as the order parameter. The most important contribution to the concentration is associated with the field configuration for which the value of the free energy is minimum, i.e., $l^2\triangle \varphi -\frac{\rd v(\varphi)}{\rd\varphi }=0$, where $v(\varphi)=-\frac{1}{2}\mu ^{2}\varphi ^{2}+\frac{1}{4}\lambda \varphi ^{4}-\epsilon \varphi$ is the potential energy in our case. When the difference between the values of the effective potential at its minima small compared with the barrier height \cite{lang,lin}, the formation of a single cluster can be described by the expression
\begin{equation}
F=4\piup \int\limits_{0}^{\infty }\rd r\,r^{2}\left[ \frac{l^2}{2}\left( \frac{%
	\rd\varphi }{\rd r}\right) ^{2}+v\left( \varphi \right) \right] =-\frac{4\piup }{3}%
r^{3}\epsilon +4\piup r^{2}\sigma.  \label{14}
\end{equation}
Here, $\sigma $ can be interpreted as the surface energy of the cluster boundary that is
equal to the free energy corresponding to the solution of the one-dimensional
problem, i.e.
\begin{equation}
\sigma =\int\limits_{-\infty}^{\infty }\rd r\left[ \frac{l^2}{2}\left( \frac{\rd\varphi 
}{\rd r}\right) ^{2}+v\left( \varphi \right) \right] =l\int\limits_{-\varphi_{0}}^{\varphi_{0}
}\rd\varphi\, \sqrt{2v\left( \varphi \right) }, \qquad \varphi_{0}=\frac{\mu}{\sqrt{\lambda}}. \label{15}
\end{equation}
The radius of the new phase cluster corresponds to the extremum of the free energy. Thus, we have the values $\sigma=({2\sqrt{2}}/{3})({l\mu^{3}}/{\lambda})$ and $R_{c}={2\sigma }/{\epsilon }=({4\sqrt{2}}/{3})({l\mu^{3}}/{\lambda\epsilon})$.

The instability of the homogeneous particle distribution therefore leads to the formation of particle-rich regions accompanied by particle-depleted regions. The latter are occupied predominantly by the liquid-crystal phase. Thus, the formation of an inhomogeneous particle distribution is simultaneously associated with the formation of regions in which the director field of the liquid crystal must satisfy additional boundary conditions. This provides the basis for the elastic distortions and defect structures considered below.

The formation of voids can be described in a similar way by introducing a new variable, $\phi=1-\varphi$, which describes the state of the system in terms of the absence of particles at different spatial points. In terms of the new variable $\phi$, the free energy has the same form as before (\ref{APFE}), but with renormalized coefficients: 
\begin{equation}
 \widetilde{\mu}^{2}=\mu^{2}=V-\frac{kT}{c(1-c)}, \hspace{5mm} V=\int U( \rho)\rd \rho, \hspace{5mm} \widetilde{\lambda}=\lambda, \hspace{5mm} \widetilde{\epsilon}=\epsilon-2c\int U(\rho)\rd \rho.
\end{equation}
These coefficients are determined from the corresponding previous coefficients. Such renormalization is done to include the additional contribution into the linear term of (\ref{APFE}) leaving the nonlinear coefficients unchanged.
In terms of a new function $\phi$, we can obtain the size of the cell as void cluster. 

In the present approach, the size of the voids as a new phase of the cavity without particle can be obtained as in the previous case in the form: $\widetilde{R}_{c}=({4\sqrt{2}}/{3})({l\widetilde{\mu}^{3}}/{\widetilde{\lambda}\widetilde{\epsilon}})$. From this formula we can conclude that the size of the void is much bigger than the size of the cluster, which can be formed in this system too. The probability of the formation of the cavity can be written in the same form in terms of the new variables as a result of the thermodynamic description of the cellular structure formation. The size of a cell depends on the concentration of particles. This is the general formula for obtaining the probability of the formation of the voids without particles, and it coincides with the formula, which presents a general description of the formation of a cluster of the new phase \cite{lev4}. The solvent-induced phase separation is driven by the minimum of the free energy. In the present approach we can estimate the size of the voids as the characteristic length of instability of the nonuniform distribution of particles.

\section{Formation of cellular structure in the presence of an electric field} 

\begin{figure}[!t]
\centering
\includegraphics[width=0.9\textwidth]{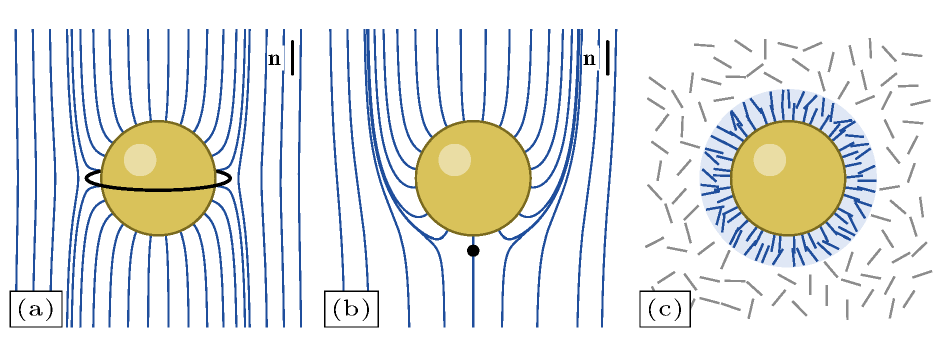}
\caption{(Colour online) Director field (lines) around a spherical colloidal particle with homeotropic anchoring. (a)~Quadrupolar configuration with an equatorial disclination ring (Saturn ring) in the nematic phase. (b)~Dipolar configuration with a point defect (hyperbolic hedgehog) in the nematic phase. (c)~Particle in the isotropic phase, surrounded by a thin layer of surface-induced (paranematic) orientational order; the bulk liquid crystal is disordered. The bar $\mathbf{n}$ indicates the director far from the particle.}
\label{fig:defects}
\end{figure}

To describe the peculiarities of the behavior of a system of macroparticles in the mesophase, it is necessary to take into account their interaction via the director elastic field. We have already shown that a foreign macroparticle produces a liquid-crystal distortion in a region much larger than the particle itself and thus leads to an effective interaction with another similar macroparticle via the deformation of the director field. These macroparticles may also be regarded as particles surrounded by a ``solvate shell'', provided that the interaction between the particle and the mesophase molecules is much stronger than the intermolecular interactions responsible for the formation of the mesophase. Such a formation can be regarded as a macroparticle of the size which is equal to the size of the deformation coat around the particle. Typical configurations of the liquid crystal around such a particle are shown in figure~\ref{fig:defects}. In the nematic phase, the deformation coat contains a topological defect, either an equatorial disclination ring (a) or a point defect (b), whereas in the isotropic phase it reduces to a thin layer of surface-induced orientational order (c). 
Its interaction with another similar formation can therefore be described in terms of the deformation of the director field \cite{lev2,lev3}. Within this treatment, for spherical macroparticles, appropriate boundary conditions can be imposed on the director at the surface of such a formation. In this sense, the interaction between spherical macroparticles is also associated with the deformation of the director elastic field in the mesophase in which the particles are dispersed.

Having determined the energy of interparticle interaction, we can study the thermodynamic behavior of the set of such macroparticles and describe the conditions for the formation of a new structure. The nature and intensity of the interparticle interaction between foreign macroparticles in a nematic liquid crystal can be such that they lead to a temperature or concentration phase transition and create a spatially inhomogeneous distribution of macroparticles. This transition is of the first order, which can be accompanied by the formation of topological defects in the region of a pure liquid crystal free from particles.
Finally, the formation of regions with pure liquid crystal ordering can determine the scale of the inhomogeneous distribution of macroparticles. To demonstrate the mechanism and nature of this phase transition, we consider a system of foreign spherical macroparticles. In this case, the free energy of the system of macroparticles in a liquid crystal, in the self-consistent field approximation, can be written as:
\begin{equation}
F=F_{p}+F_{s}+F_{n}+F_{e},  \label{SFE}
\end{equation}
where $F_{p}$ and $F_{s}$, as previously defined, are the free energy of particles interaction, equation~(\ref{FE1}), and the entropy part, equation~(\ref{FE2}), respectively, expressed in terms of the spatial distribution function $f(\mathbf{r})$ of the macroparticles in the nematic liquid crystal. The phenomenological free energy associated with the elastic deformation of the nematic liquid crystal \cite{b1,gen} can be written in the well-known form:
\begin{equation}
F_{n}=\frac{1}{2}\int \{K_{11}(\operatorname{div} \mathbf{n})^{2}+K_{22}(\mathbf{n}\cdot \operatorname{rot} \mathbf{n}%
)^{2}+K_{33}(\mathbf{n}\times \operatorname{rot} \mathbf{n})^{2}\}\rd^3\mathbf{r},  \label{4}
\end{equation}
where $K_{ii}$ are the Frank elastic constants, and $\mathbf{n}$ is the director describing the elastic deformation produced by all foreign macroparticles. In the presence of an external electric field we must take into account the additional part of the free energy, which can be written as 
\begin{equation}
F_{e}=\frac{1}{2}\int \rd\mathbf{r}\,\varepsilon_0\varepsilon _{ij}E_{i}E_{j},  \label{5}
\end{equation}
where $\varepsilon _{ij}$ is the dielectric tensor of the liquid crystal. In the case of cluster formation, the elastic energy of the liquid crystal is determined by the director deformation in the region occupied by the liquid crystal and by the effective interaction energy. The free energy of the nematic deformation in the absence of macroparticles can therefore be rewritten in the form
\begin{equation}
F_{d}\left( \varphi \right) =\int \rd\mathbf{r}\{1-f(\mathbf{r})\}m\epsilon_{E}(\mathbf{r}).
\label{6}
\end{equation}
Here, $m$ denotes the number of regions of pure liquid crystal produced by the nonuniform distribution of the particles. In the presence of an external electric field, we must take into account that the dielectric tensor has an isotropic and an anisotropic part. The isotropic part of the dielectric permittivity of a liquid crystal containing foreign particles can be written as
\begin{equation}
\varepsilon(\mathbf{r}) =f(\mathbf{r})\varepsilon _{p}+[1-f(\mathbf{r})]\varepsilon _{lc}, 
\end{equation}
where $f(\mathbf{r})$, as previously defined, is the relative concentration of the particles in the liquid crystal. The additional free energy in the presence of an external electric field can be written as
\begin{equation}
F_{e}=\frac{1}{2}\int \rd\mathbf{r}\,\varepsilon_0\left[\varepsilon _{lc}E^{2}+f(\mathbf{r}) 
	(\varepsilon _{p}-\varepsilon _{lc})E^{2}\right].
\end{equation}
The minimum of the free energy in equation~(\ref{SFE}) corresponds to a self-consistent field solution for~$f(\mathbf{r})$. Each thermodynamic state of the system corresponds to a solution that describes a particular phase of the macroparticle arrangement. If the distribution is inhomogeneous, then the solution describes a stable phase determined by the temperature and the character of the interaction. An efficient way of obtaining such a distribution was proposed in \cite{kha}. As before, a spatially nonuniform distribution is written as $f(\mathbf{r})=c\pm\varphi(\mathbf{r})$, where $c$ is the average relative concentration of the particles. If the concentration inhomogeneities are smooth and their scale is much larger than the interparticle distance, the quantity $\varphi(r)$ can be interpreted as the local change of the macroparticle concentration in a spatial point. Passing to a continuum description, we can write the free energy increment associated with the inhomogeneous macroparticle distribution as a power-series expansion, as previously. Using the long-wavelength expansion of the concentration, we can rewrite the part of the free energy that depends on the change of the macroparticle concentration in the form of equation~(\ref{APFE}), where $\epsilon=m\epsilon_E(\mathbf{r})$ and the other coefficients remain unchanged.

The expression~(\ref{APFE}) is a Landau-type free energy describing a first-order phase transition in a system of macroparticles in a nematic liquid crystal in the presence of an external electric field. The same form of the free energy is also valid in the absence of an external field. In the presence of an external electric field
\begin{equation}
\epsilon_{E}=\frac{1}{2}\varepsilon_0(\varepsilon _{p}-\varepsilon_{{lc}})E^{2},
 \end{equation}
which represents the deformations of the pure liquid crystal created by the distribution of macroparticles. The parameter $m$ determines the number of regions of pure liquid crystal without particles that arise when a non-uniform distribution is formed.

To determine the condition under which a homogeneous distribution of macroparticles becomes unstable, we need to find all coefficients introduced above. It is well known that the minimum of the functional corresponds to a spatially inhomogeneous distribution of macroparticles only when the coefficient $\mu^{2}$ changes sign. This condition can be satisfied only for a certain nature of the interparticle interaction. In other words, we can ask the question at what value and nature of the interparticle interaction, at a given temperature, a heterogeneous distribution of particles can be realized. The temperature of the phase transition to a state with a heterogeneous distribution of macroparticles can be determined from the following relation:
\begin{equation}
kT_{c}=c(1-c)V.  \label{9}
\end{equation}
As shown in \cite{Ch,lev3}, the pair interaction potential between two spherical macroparticles in a liquid crystal takes the form 
\begin{equation}
\frac{U}{4\piup K}= \frac{Q^{2}}{\rho ^{5}}\left(3-30\cos ^{2}\theta
+35\cos ^{4}\theta  \right)\exp (-\xi_{s} \rho),  \label{10}
\end{equation}
where $Q$ is the quadrupolar deformation moment created by each macroparticle, and $\theta$ is the angle between the director and the vector connecting the particles. The screening length is given by $\xi_{s} ^{-1}\approx \sqrt{K/WnS}$, where $K$ is the Frank elastic constant, $W$ is the anchoring energy, and $S$ is the surface area of a particle. The presence of the macroscopic concentration $n$ of particles leads to the screening of the pair interaction potential. The presence of a large number of sources of elastic deformation leads to the screening of direct interaction through these deformations. In this case the critical temperature of the loss of stability of the homogeneous macroparticle distribution is determined by the expression
\begin{equation}
kT_{n}\simeq c\left(1-c\right)\frac{A}{R_{0}^{2}}E_{3}(\xi_s R_{0}),  \label{11}
\end{equation}
where 
$ A=\frac{6}{\piup K}\left(\frac{4\piup W R_{0}^{4}}{15}\right)^2$
is the coefficient characterizing the energy
of interaction between foreign spherical macroparticles in a nematic liquid
crystal. Here, $E_{n}(\xi_s R_{0})$ is the exponential integral of order~$n$. 

For a system of large spherical macroparticles of radius $R_{0}$ in the isotropic phase, interacting through a change in the scalar order parameter, the interaction is known and takes the form  \cite{lev3}
\begin{equation}
U_{p,p^{^{\prime }}}=-\frac{1}{2}\left(\frac{WR_{0}}{K}\right)\left(2\piup WR_{0}^{2}\right)%
\frac{R_{0}}{\xi }\frac{\exp (-{\rho }/{\xi })}{\rho }.
\end{equation}
Here, $\xi $ is the nematic correlation length. In this case  
\begin{equation}
V=\left(\frac{WR_{0}^2}{K}\right)\left(\piup WR_{0}^{2}\right)\left(\frac{R_{0}}{\xi }\right)^{3}.
\end{equation}
The criterion of instability, given by the relation $kT_{s}=c(1-c)V$, can be interpreted as the condition for the formation of a spatially non-uniform macroparticle distribution at a given temperature, which depends on the concentration of macroparticles in the isotropic phase.

The effective free-energy contribution associated with cluster formation in this case is given by
\begin{equation}
F=(1-c)m\,\epsilon_{E}(R)+\frac{4\piup \sigma ^{3}\lambda }{3\mu ^{2}m^{2}\epsilon_{E}^{2}(R)}.
\label{16}
\end{equation} 
We assume that the topological defects generated by the initially homogeneous distribution of macroparticles are localized on a length scale smaller than the characteristic scale of the director deformation associated with the order-parameter variation. Under this assumption, the number of disclinations in the liquid crystal can be determined. To this end, we have to find its condensate value from minimum of the free energy. Thus, in the three-dimensional case, we obtain
\begin{equation}
m\,\epsilon_{E}(R)=\left(\frac{128\sqrt{2}\,\piup }{81}\right)^{\frac{1}{3}}\frac{l\,\mu ^{7/3}}{\lambda ^{2/3}(1-c)^{1/3}}.  \label{17}
\end{equation}
It is important to note the presence of many defects in both mesophases, although their nature is different in each case. Such a defect structure corresponds to a minimum of the free energy of the system, in which the interaction between the spherical particles introduced into the liquid crystal is mediated by the deformation of the director elastic field. The equilibrium distribution of the spherical macroparticles is therefore spatially non-uniform. The spatially non-uniform distribution of the introduced particles causes the occurrence of areas with plenty of defects. The mutual influence of particles and liquid crystal results in a non-uniform distribution of interacting particles and defects in the liquid crystal. Thus, a new soft composite structure is formed, whose properties differ from those of its individual components. The characteristic dimensions of the spatially inhomogeneous distribution of the macroparticles therefore serve as a criterion for the first-order phase transition with cluster formation in a system of foreign macroparticles dispersed in a nematic liquid crystal.

\section{Field-induced modification of the cellular structure of liquid-crystal colloids}

The characteristic size of the cellular structure depends on the concentration of colloidal particles. The coefficient
\begin{equation}
l_{lc}^{2}\simeq\frac{1}{\xi_{s}^{2}}\frac{A}{R_{0}^{2}}\exp(-\xi_{s} R_{0})
\end{equation}
in the free energy determines the characteristic length scale of the spatially nonuniform structure. For the system considered here, the analytical calculation gives
\begin{equation}
R_{lc}\simeq\sqrt{\frac{3T_{n}}{T_{n}-T}}\,\xi_{s}^{-1},\qquad\xi_{s}^{-1}\simeq\sqrt{\frac{K}{W\,n\,S}}.
\end{equation}
In the limit $n\rightarrow0$, the characteristic length $R_{lc}$ tends to infinity, while the number of particle-depleted regions tends to zero. Thus, the system approaches a homogeneous nematic phase.
In the nematic phase, the deformation energy density associated with the characteristic size $R_{lc}$ can be estimated as
\begin{equation}
\epsilon_{lc}\simeq\frac{K}{R_{lc}^{2}},
\end{equation}
whereas the contribution associated with the external electric field is
\begin{equation}
\epsilon_{e}\simeq
\frac{1}{2}\varepsilon_0(\varepsilon_{p}-\varepsilon_{lc})E^{2}.
\end{equation}
Here, $\epsilon_{lc}$ and $\epsilon_{e}$ denote the elastic and electric-field energy densities, whereas $\varepsilon_{p}$ and $\varepsilon_{lc}$ are the dielectric constants of the particles and the liquid crystal, respectively.

To compare the characteristic regions in the cellular and field-induced states, we denote their numbers by $N_{lc}$ and $N_e$, respectively. The relation between these numbers can be written as
\begin{equation}
\frac{N_{lc}}{N_e}=\left(
\frac{\mu_{lc}^{7}\lambda_{e}^{2}l_{lc}^{3}}
{\mu_{e}^{7}\lambda_{lc}^{2}l_{e}^{3}}
\right)^{1/3}
\frac{\epsilon_{e}}{\epsilon_{lc}},
\end{equation}
with $N_{lc}$ and $N_e$ denoting the numbers of characteristic regions in the cellular and field-induced structures. Here, the ratio $N_{lc}/N_{e}$ is determined by the relative amplitudes and characteristic length scales of the two structures, as well as by the ratio of the corresponding electric-field and elastic energy densities.

In the nematic phase, chain-like structures can also be formed under the action of an external electric field. This behavior can be explained by changes in the director configuration induced by the applied field. For planar boundary conditions, the director is initially oriented parallel to the confining surface. In this configuration, the interaction between colloidal particles contains both attractive and repulsive contributions that depend on the distance between the particles and their relative orientation. This competition can lead to the formation of spatially inhomogeneous structures in the absence of an external electric field.

When an external electric field is applied, the director configuration is modified over a characteristic electric coherence length. The corresponding length scale is determined by the competition between the Frank elastic energy and the dielectric coupling and decreases with the increasing electric-field strength. When the director configuration is changed in the region occupied by the colloidal particles, the effective interaction between the particles is also modified. Thus, the application of the electric field can change the character of the elastic interaction and, for appropriate particle orientations, can make the quadrupolar interaction attractive, favoring the formation of chain-like structures.

The interaction between two spherical macroparticles in a nematic liquid crystal has the quadrupolar form~(\ref{10}),
where $Q$ is the quadrupolar deformation moment of a macroparticle, $\rho$ is the distance between the particles, and $\theta$ is the angle between the director and the vector connecting the particles. The sign of the interaction therefore depends on the relative orientation of the particles with respect to the director field. An external electric field changes this orientation and can consequently modify the effective interaction between the particles.

The characteristic distance over which the electric field significantly affects the director configuration is determined by the electric coherence length. In the present description, it is given by
\begin{equation}
\xi_{e}^{2}=\frac{2K}{\varepsilon_0\Delta\varepsilon E^{2}},
\end{equation}
where $\Delta\varepsilon$ is the dielectric anisotropy of the liquid crystal. Thus, the electric coherence length decreases with the increasing electric-field strength. When the electric coherence length becomes comparable to the particle diameter,
$\xi_{e}\simeq 2R_{0}$, the director configuration in the region occupied by the particles can be substantially modified. For the parameters considered here, this condition corresponds to an electric field of approximately
$E\simeq0.7$~V/\textmu{}m, which exceeds the threshold $E_{c}\simeq0.5$~V/\textmu{}m obtained above.
At this field strength, the formation of chain-like structures becomes possible.

With a further increase in the electric-field strength, the electric coherence length decreases and the director field is more strongly reoriented in the region occupied by the particles. As a result, the interaction responsible for the chain-like arrangement becomes modified, and the chain-like structure can become unstable and transform into another spatially inhomogeneous structure. By contrast, in the isotropic phase, where the long-range interaction mediated by the director field is absent, increasing the electric-field strength does not produce the same chain-forming mechanism. Instead, the induced dipole--dipole interaction mainly promotes field-aligned ordering of the particles.

\section{Conclusions}
In this work, we have investigated the behavior of colloidal particles dispersed in a liquid crystal under a static external electric field, taking into account both the electrostatic dipole--dipole interaction and elastic interaction mediated by deformations of the director field. We have shown that the competition between these interactions leads to different types of spatial organization of the colloidal particles in the isotropic and nematic phases. The analysis is based on a single Landau-type free-energy functional of the particle concentration, in which the phase state, surface wetting, and the applied electric field enter through the corresponding phenomenological coefficients. This approach provides a unified description of the formation and transformation of spatially nonuniform particle distributions.

In the isotropic phase, the applied electric field induces dipole moments in the particles and promotes field-induced ordering through the dipole--dipole interactions. By analogy with electrorheological suspensions, the field-induced ordering can lead to the formation of a three-dimensional crystalline or crystal-like structure. The estimated critical field for the onset of ordering is experimentally accessible for typical colloidal particle sizes and liquid-crystal parameters.

In the nematic phase, the competition between short-range interactions associated with changes in the scalar order parameter and long-range elastic interactions mediated by the director field leads to a spatially nonuniform distribution of particles and the formation of a cellular structure. The particle-rich and particle-depleted regions are described within the same free-energy framework, while their characteristic length scales are determined by the corresponding effective coefficients and driving forces.

An external electric field modifies the director configuration and changes the balance between the competing interactions. Since the electric coherence length decreases with increasing the field strength, the field-induced structure becomes finer than the cellular one. At a sufficiently strong field, the cellular structure can be suppressed.
The applied electric field can also modify the effective interaction between colloidal particles and lead to the formation of chain-like structures. This transformation becomes possible when the characteristic length of the field-induced director deformation becomes comparable to the particle diameter. With a further increase in the electric-field strength, the chain-like structure can become unstable and transform into another spatially inhomogeneous structure.

A central result of the present analysis is that the formation of a nonuniform particle distribution necessarily produces particle-depleted regions occupied predominantly by the liquid-crystal phase. The boundaries of these regions impose additional constraints on the director field and can generate elastic distortions and defects. Consequently, the corresponding elastic and defect contributions must therefore be included in the free-energy balance of the inhomogeneous state. The coupling between the particle distribution, the scalar order parameter, and the director-field deformation provides the physical basis for the formation and transformation of cellular and chain-like structures.

Thus, the applied electric field does not act merely as an ordering field, but also as a control parameter capable of changing the type, characteristic length scale, and stability of the spatial structures formed by colloidal particles in a liquid crystal. The resulting field-induced structural transmutations arise from the field-dependent balance between electrostatic, elastic, entropic, and interfacial contributions to the free energy.
\newpage
\section*{Acknowledgement}

The authors thank the Editors for the opportunity to contribute this paper to the Special Issue of \textit{Condensed Matter Physics} dedicated to the 70th birthday of Prof. Andrij Trokhymchuk. B.~L. is grateful to Prof. Andrij Trokhymchuk for valuable discussions on colloidal science and related problems in condensed matter physics.

This work was carried out within the framework of the research topic of the Department ``Stochastic processes in condensed media, biological systems and radiation fields'' (project No. 0125U000031).

%\subsection{Ukrainian part}
%\label{ua-part}

%
%% If you have problems with typesetting in ukrainian uncomment lines below.
%
 
%\newpage

\ukrainianpart

\title{Структурні перетворення в рідкокристалічних колоїдах під дією зовнішнього електричного поля}
\author{A. Ребеш, Б. Лев}
\address{Інститут теоретичної фізики ім. М.М. Боголюбова НАН України, вул. Метрологічна 14-Б, 03143 Київ, Україна}

\makeukrtitle

\begin{abstract}
\tolerance=3000
Ми теоретично досліджуємо особливості поведінки твердих частинок, диспергованих у рідкому кристалі, та утворення нових структур під дією зовнішнього електричного поля. Сферичні колоїдні частинки взаємо\-дiють через пружну деформацію директора рідкого кристала, що може може зумовлювати нетривіальну колективну поведінку та формування просторово впорядкованих структур. Зовнішнє електричне поле індукує дипольний момент у кожній частинці, а відповідні додаткові диполь-дипольні взаємодії можуть призводити до формування тривимірних кристалічних структур в ізотропній фазі. У нематичній фазі можуть спостерігатися як комірчасті, так і ланцюжкові структури. Ми пропонуємо просту теоретичну модель для опису та пояснення нетривіальної колективної поведінки рідкокристалічних колоїдів і структурних перетворень під дією постійного зовнішнього електричного поля.
\end{abstract}

\lastpage
\end{document}